\documentclass[twocolumn]{article}
\usepackage{authblk}
\usepackage{graphicx}
\usepackage{xcolor}
\usepackage{hyperref}
\usepackage{natbib}
\usepackage{float}
\usepackage[margin=2cm]{geometry}

\title{\textbf{Probing the cold ISM in the Milky Way, M31 and
Magellanic Clouds with {\it Roman}: identification of quasars
behind their disks}\footnote{Write up of a contributed talk,
presented at SS22 {\it Getting ready for Science with the
Nancy Grace Roman Space Telescope} at The European Astronomical
Society Annual General Meeting, 29 June -- 3 July 2025, Lausanne,
Switzerland.}}

\author[1]{Valenitn D. Ivanov}
\affil[1]{\small European Southern Observatory, Karl-Schwarzschild-Str. 2,
85748 Garching bei M\"unchen, Germany; vivanov@eso.org}

\date{July 1, 2026}

\begin{document}

\maketitle

\abstract{
The cold ISM in the Milky Way and in nearby galaxies is
difficult to detect and characterize, except in absorption.
This requires the identification of background objects,
preferably with flat spectra and distant quasars are well
suited for this purpose. However, blending with the
intervening population of the Milky Way and the nearby
galaxies, and the dust in them modifies quasar colors due
to blending and reddening, making the quasar identification
more challenging. Here we report a study of quasar selection
strategies with the {\it Roman} filter set and conclude that
combined optical - near-infrared (NIR) color-magnitude
diagrams (CMDs) have an advantage over purely optical or
purely NIR CMDs. Furthermore, we underline that variability
monitoring can significantly improve the success rate of
such a selection.

\vspace{3mm}
}

\section{Introduction}

The cold interstellar matter (ISM) is the most difficult to probe
among the different phases of the ISM, because it emits very little
in the radio (Hydrogen 21\,cm line). This leaves absorption lines
imprinted by the ISM onto the spectra of high-redshift background
quasars as an alternative to probe this material: quasars serve as
background light sources (\cite{2000ApJS..129..563S}).
Unfortunately, the most informative absorption lines are in the
rest-frame ultraviolet, so these studies are limited to space-based
observations (\cite{2014ApJ...787..147F}) when it comes to nearby
systems or high-redshift systems. Both these observations benefit
from bright quasars to optimize the observations and from large
quasar samples to probe the spatial variations of the ISM properties.

\section{Searches for quasar behind nearby galaxies}

The latter requirement brings up the issue of efficient quasar
searches. Large wide-field surveys like SDSS
(The Sloan Digital Sky Survey; \cite{2000AJ....120.1579Y}),  DESI
(Dark Energy Spectroscopic Instrument; \cite{2016arXiv161100036D})
and more recently {\it Gaia} (\cite{2016A&A...595A...1G})
have provided combined multi-band photometry for selection of
candidates and the possibility to follow-up spectroscopically on
massive scale. They have been yielding large all-sky quasar samples
(\cite{2011ApJS..194...45S,2023ApJ...944..107C,2024ApJ...964...69S}).
These catalogs are indispensable for studies of the ISM in our own
galaxy, but they are still insufficient for probing the ISM of
other, particularly nearby galaxies like the Large and Small
Magellanic Clouds, M31 and M33, where the quasar identification is
hampered by the crowding from foreground stars and the dust that
reddens the quasars modifying their colors. Finding quasars behind
these galaxies is also valuable for proper motion measurements. These
quasars serve as reference sources that anchor the extremely small
extragalactic proper motions (\cite{2024A&A...692A..30R}).

\begin{figure}[h!]
\centering
\includegraphics[width=8.5cm]{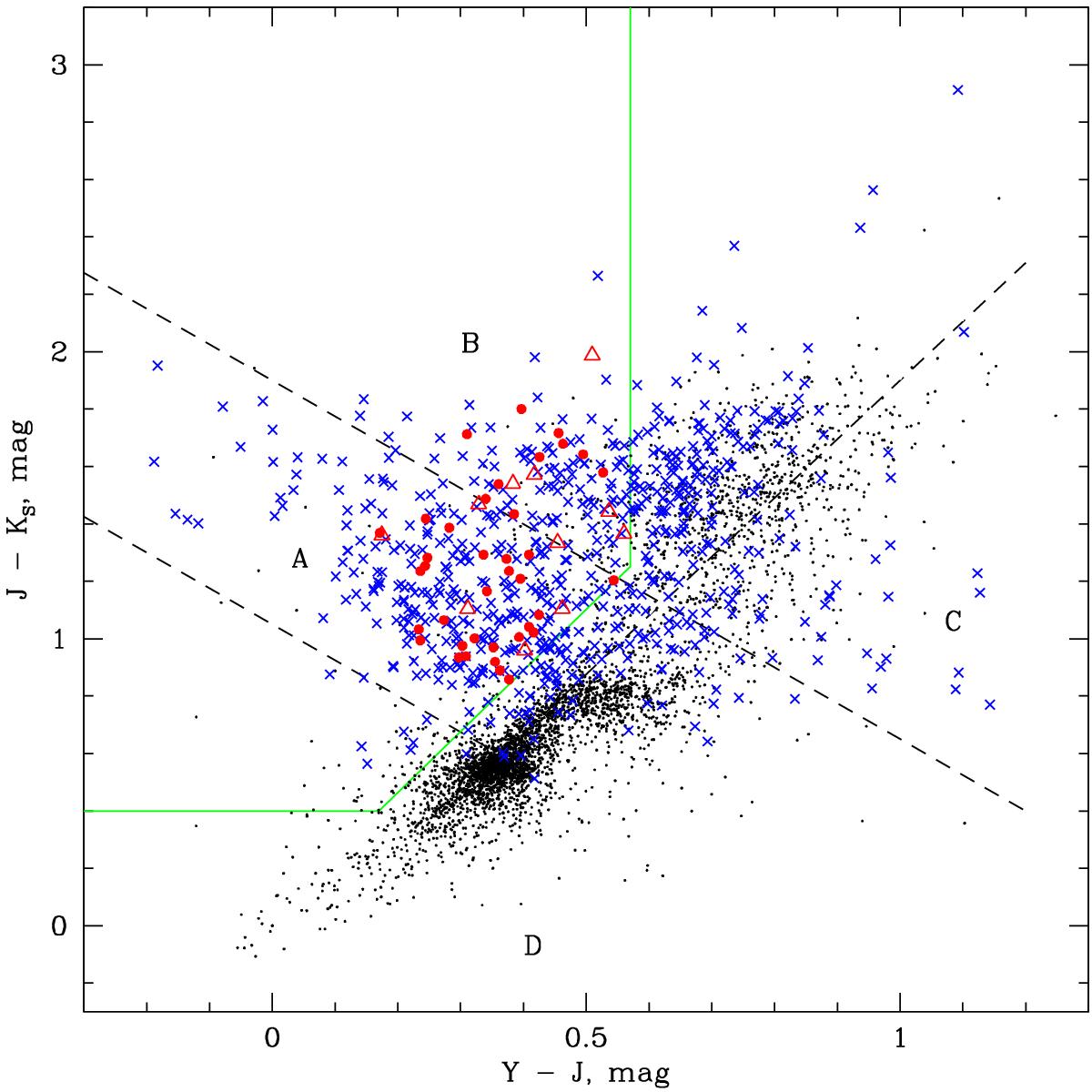}
\caption{Color--color diagram (reproduced from
\cite{2016A&A...588A..93I}) demonstrating the color selection of
quasar candidates, based on the VMC survey (\cite{2011A&A...527A.116C})
The dashed black lines mark regions where known quasars are found.
The green line marks the planetary nebulae locus.
Blue x’s and solid red dots show spectroscopically confirmed
quasars (\cite{2013ApJ...775...92K,2024A&A...687A..16I}). False
positives are shown with red triangles (\cite{2024A&A...687A..16I}).
Black dots demonstrate the locus of ``normal'' LMC stars and some
contaminating background galaxies.}
\label{fig:cmd}
\end{figure}

\begin{figure*}[h!]
\centering
\includegraphics[width=17.6cm]{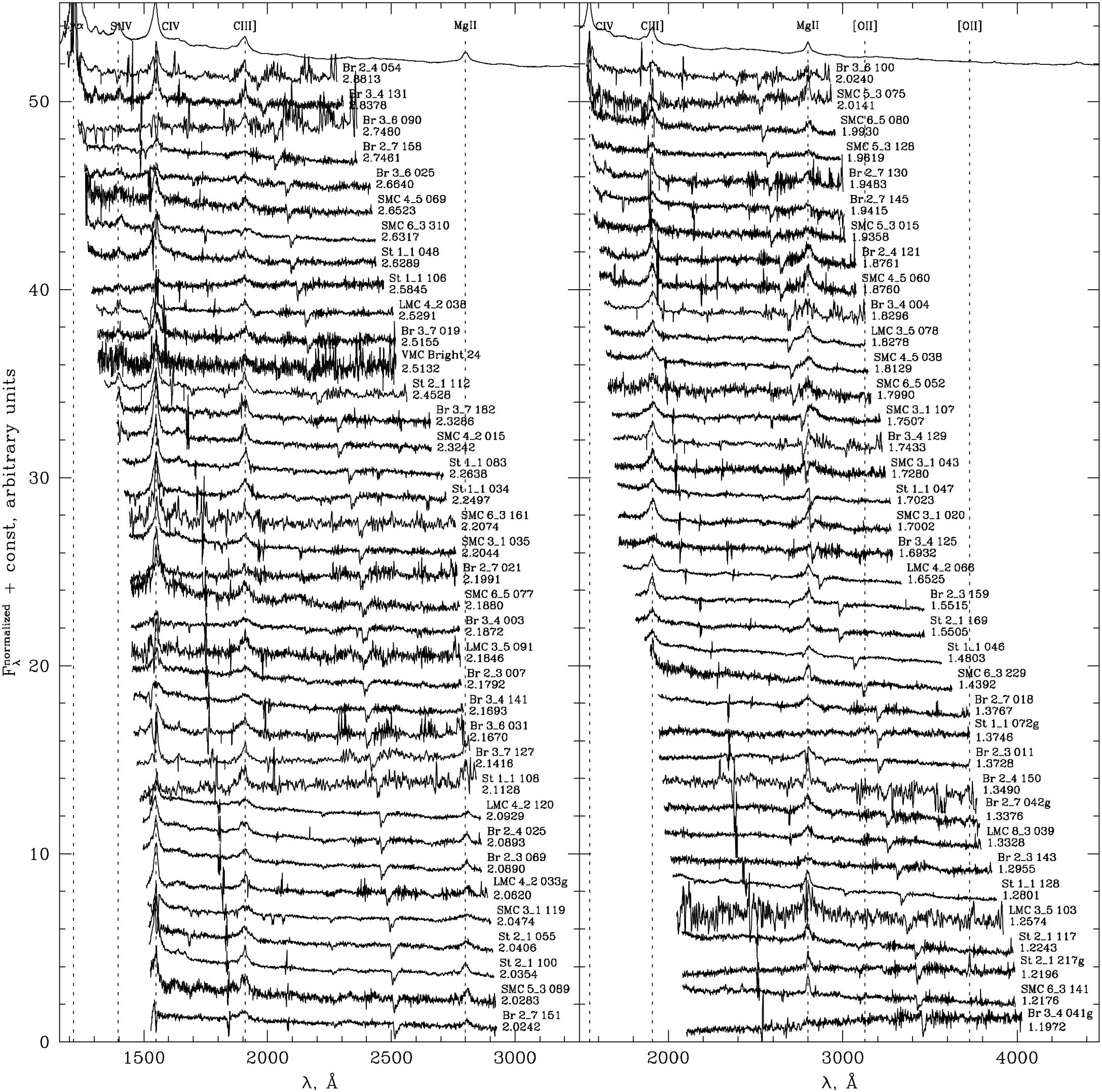}
\caption{Spectra of some confirmed quasars behind the Magellanic
Cloud system sorted by redshift and shifted to the rest-frame
wavelength (reproduced from \cite{2024A&A...687A..16I}). The spectra
for objects with redshift below $z$$\sim$1.4 include only one
prominent broad emission line. The composite QSO spectrum
(\cite{2001AJ....122..549V}) is also shown (solid line on the top).}
\label{fig:wavl_coverage}
\end{figure*}

Specialized, targeted searches for quasars behind nearby galaxies
that account for the contamination and the reddening are needed.
The infrared colors (Fig.\,\ref{fig:cmd}) have proved extremely
efficient for this purpose because they are less affected by
reddening and deliver better seeing and angular resolution,
separating well the quasars from the foreground stellar
populations (\cite{2013A&A...549A..29C}). The selection efficiency
is improved by adding variability information: a simple light
curve linear fit and a constraint on the slope of that fit
$|$slope$|$$>$0.0001\,mag\,d$^{-1}$ proved sufficient to increase
the selection rate to $>$70\%, when added to the color selection.
The number of epochs is relatively limited, typically 12--16, but
it is important that they cover a baseline of at least 500\,d
(\cite{2016A&A...588A..93I}, fig. A.2). The ultimate confirmation
of the candidates' nature is the presence of broad emission lines
in their spectra. A low-resolution (R$\sim$300) spectroscopy is
sufficient for resolving lines that are a few
thousand kilometers wide. More critical is the wide wavelength
coverage (e.g. $\lambda$=445--865\,nm for the 300V+10 + GG435+81
setting of FORS2 at VLT; \cite{1998Msngr..94....1A}) of the
spectroscopy that maximizes the number of detected broad emission
lines. For any redshifts below $z$$\sim$4.1 this gives detects at
least two prominent lines, except for $z$$\sim$1.1-1.4 when the
only detectable feature is Mg\,{\sc ii} 2800\,$\AA$
(Fig.\,\ref{fig:wavl_coverage}). In the latter case, it is still
possible to confirm the quasar nature of the candidate and to
measure a reliable redshift, because this line is the only
isolated broad line in quasar spectra (\cite{2001AJ....122..549V}),
so if a broad feature is present in the spectrum, it is securely
Mg\,{\sc ii}. In other words, if we see only one broad line in
the spectrum with this broad coverage, it must be Mg\,{\sc ii}.
Summarizing, this program to search for quasars behind the
Magellanic system (including the Large and Small Magellanic Clouds,
the Bridge and the Stream) has confirmed so far 173 objects
spanning redshifts from $z$$\sim$0.1 to 4.1
(\cite{2013A&A...549A..29C,2016A&A...588A..93I,2024A&A...687A..16I}).
These criteria helped also to identify over 3600 quasar candidates
that are still awaiting spectroscopic follow-up.

It is worth noting that the {\it Roman} grism also faces the single
line challenge,
but for a different redshift range from $z$$\sim$2.8 to $\sim$5.8
where again Mg\,{\sc ii} 2800\,$\AA$ is the only detectable line
(\cite{2026arXiv261240201W}). This is a problem, but also an
opportunity to complement and verify redshift estimates by combining
spectroscopic follow-up form the ground-based facilities and
{\it Roman}.

Finding quasars behind M31 is a much more challenging task than behind
the Magellanic system, because of the more severe crowding and
extinction. Furthermore, the smaller angular size of M31 limits the
selection to fainter quasars, making the confirmation more challenging.
Some quasars were reported before
(e.g., \citet{2013AJ....145..159H,2018ATel12250....1N,2019RAA....19...29L,2019AJ....157..227M}).
The first systematic search collected the previously confirmed objects
and reported some newly confirmed ones, selected from the mid-infrared
colors (following \cite{2012MNRAS.426.3271M}). This brought the total
number of known quasars within the $\mu_B$=26\,mag arcsec$^{-2}$ isophote
to 124 (\cite{2026A&A...708A..20N}). They compared the intrinsic colors
of quasars at the redshift of each object with the apparent colors to
measure the dust reddening in M31, but found no correlation with the
existing reddening maps of that galaxy
(\cite{2014ApJ...780..172D,2015ApJ...814....3D}), probably because of
a bias in the quasar selection: quasars located behind low-extinction
regions, e.g. between the spiral arms are brighter and easier to
identify and confirm. This result underlines how important it is to
extend the search and confirmation programs to fainter apparent
magnitudes.

\section{Selecting quasars with {\it Roman}}\label{sec:select_roman}

The {\it Roman} space telescope is a 10-year (with possible extensions)
NASA mission launched on 30 August 2026 into a Sun–Earth L2 orbit. The
telescope has a 2.4-meter diameter primary mirror and carries two
scientific instruments: (i) a wide field camera covering the wavelength
range from 0.5\,$\mu$m to 2.3\,$\mu$m. It is equipped with:
\begin{itemize}
\item a wide-field camera with 2.8\,deg$^2$ field of view and a pixel
size of 0.11\,arcsec, with a set of filters in the range 0.48-2.0\,$\mu$m
and a grism for slitless spectroscopy covering 1.0-1.93\,$\mu$m at a
resolving power of R$\sim$475–900;
\item a coronograph covering 575--825\,nm for exoplanet studies.
\end{itemize}
The scientific objectives of {\it Roman} are extremely broad and
include exoplanets, the Milky Way and
cosmology. In short, this is a facility that delivers the {\it Hubble}
angular resolution over hundred times the {\it Hubble} area.
Furthermore, the wide-field capability of the telescope is extremely
important in the era of large satellite constellations in low-Earth
orbits that contaminate the wide-field surveys carried out from the
ground (\cite{2020A&A...636A.121H,2026A&A...712A.241H}).

A dedicated M31 and M33 survey was granted observing time with {\it
Roman} during the Cycle 1 call\footnote{A Legacy Survey of Andromeda
and Triangulum with {\it Roman}, Program ID 2002, PI K. Gilbert,
allocated time 310.7 hr,
\url{https://roman.ipac.caltech.edu/page/roman-program-2002}.} raising
the question of whether quasars behind these galaxies can be identified
with the impending new data.

To explore the color properties of the quasars in {\it Roman} we
selected a subset of bona fide quasars from the SDSS DR16 quasar sample
(\cite{2021arXiv210512985F}). We used their SDSS $griz$ photometry. To
build a random stellar sample we offset the quasar coordinates by
10\,arcmin and took their closest matches at the new position. The
infrared $JHK_S$ measurements were determined by matches within
0.2\,arcsec in
2MASS (The Two Micron All Sky Survey; \cite{2006AJ....131.1163S}).
Thus, we created a combined optical-infrared quasar and stellar color
catalogues of about 12,000 objects each. Not all objects have all colors,
though, so the number of points on individual panels is typically lower.

\begin{figure}[h!]
\centering
\includegraphics[width=8.5cm]{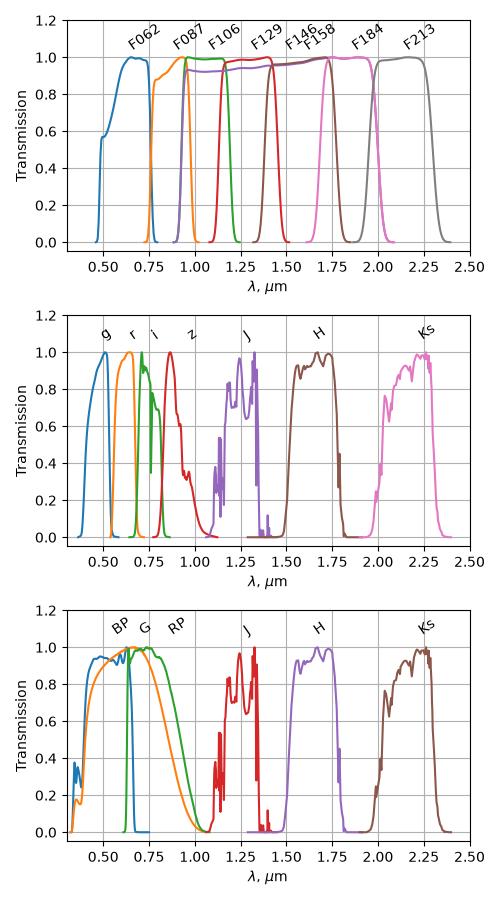}
\caption{Comparison of the transmission curves for the {\it Roman},
{\it Gaia} $BP$, $G$ and $RP$, SDSS $griz$ and 2MASS $JHK_S$ filters.}
\label{fig:filt}
\end{figure}

The transmission curves of {\it Roman} filters do not match exactly
ether the SDSS $griz$ or the 2MASS $JHK_S$ transmission curves
(Fig.\,\ref{fig:filt}) but they are the closest available for this
preliminary investigation: $i$ and $z$ are close to $F062$ and $F087$,
respectively, while $J$, $H$ and $K_S$ map onto $F129$, $F158$ and
$F213$, respectively. The {\it Gaia} (\cite{2016A&A...595A...1G}) pass
bands are also included in this comparison and it is clear that the
$BP$ and $RP$ filters map reasonably well onto F062 and F087, hinting
at a possible synergy between {\it Roman} and {\it Gaia}.

\begin{figure*}[h!]
\centering
\includegraphics[width=17.6cm]{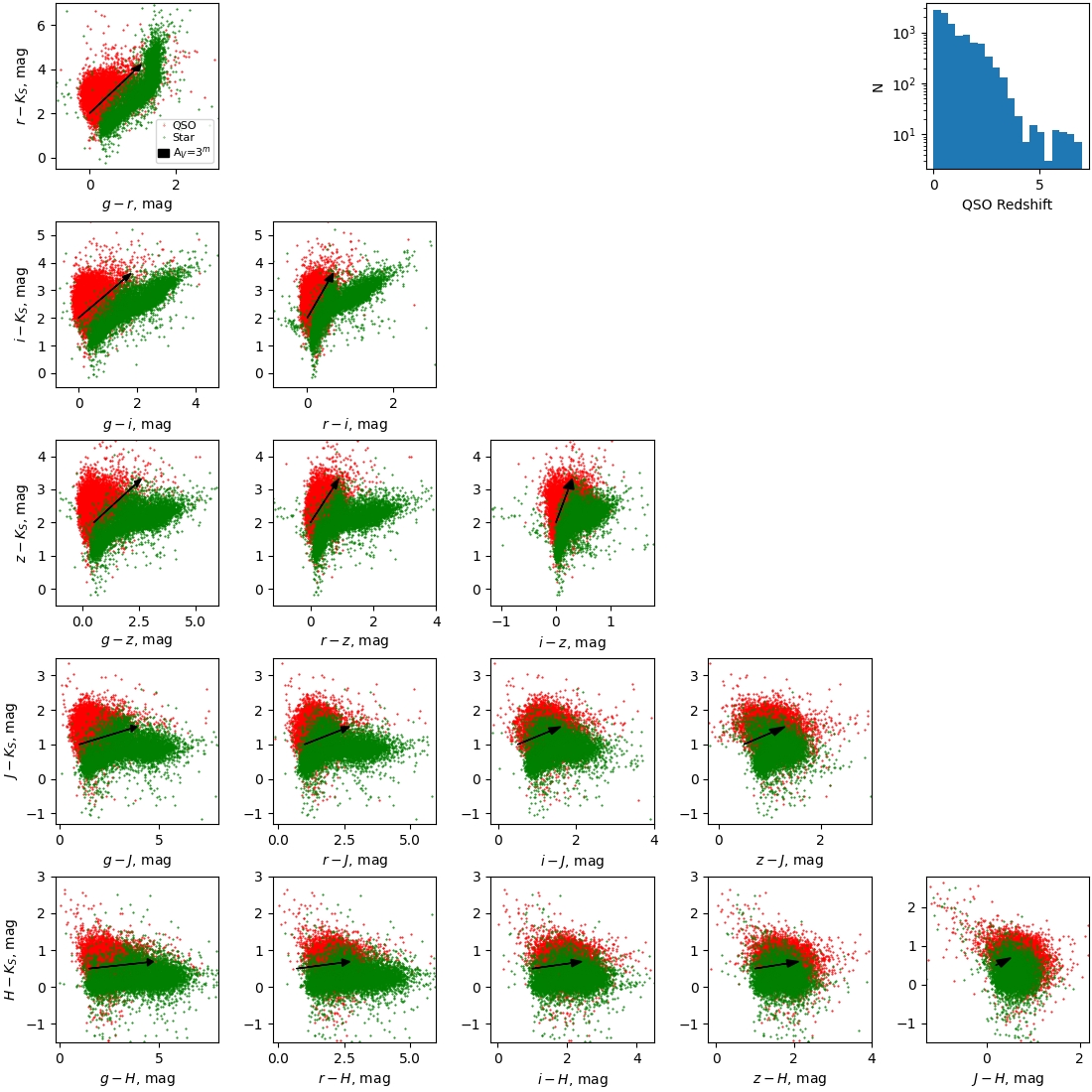}
\caption{Quasar to star separation on various color-magnitude diagrams
for $ugriz$ and $JHK_S$ bands in the triangular plot in the lower left.
The SDSS quasars are shown in red and random stars are shown in green.
A reddening vector for A$_V$=3\,mag is also shown as a black arrow in
each panel. The panel on the top right presents a histogram of the
quasar redshifts.}
\label{fig:roman_cmds}
\end{figure*}

Next, we built color-magnitude diagrams, combining the SDSS and 2MASS
filters (Fig.\,\ref{fig:roman_cmds}) and inspected the various options.
The panels are ordered according to the central wavelengths of the
filters. Some filter combinations like $H$$-$$K_S$ are omitted because
the quasar and stellar colors do not change much in them.
Remembering that the intrinsic reddening in the foreground galaxies
can be significant (\cite{2014ApJ...780..172D,2015ApJ...814....3D}),
we also consider the direction of the reddening vector on each panel,
to see how the reddening affects the separation between quasars and
stars: in the best case, the reddening should be parallel to the line
that divides the quasar and stellar loci.

Clearly, there is no color combination that yields a perfect separation
between quasars and stars. In fact, in most cases the two loci overlap
significantly, especially in the lowest two rows and there is an
improvement trend to the left. This behavior makes the combinations
that include a mixed optical--infrared color on the Y-axis and a purely
optical color on the X-axis somewhat better. For example, $i$$-$$K_S$
vs. $g$$-$$i$ and $z$$-$$K_S$ vs. $g$$-$$z$ stand out. For {\it Roman}
or {\it Gaia} there will be similar combinations: $F087$$-$$F213$ vs.
$F062$$-$$F087$ and $RP$$-$$F213$ vs. $BP$$-$$RP$. Furthermore, for
them the reddening vector is roughly parallel to the quasar-star
dividing line, helping to preserve the separation even in the most
dust-rich regions.

\section{Summary and Conclusions}\label{sec:summary}

The {\it Roman} space telescope opens a new era in the wide-field
near-infrared surveys because of the combinations of its exemplary
angular resolution, wide field of view and superb sensitivity due to
the low sky background in space. A number of recent
works have investigated the quasar yield from {\it Roman}, mostly
concentrated on high-redshift objects, with e.g., $z$$\sim$6.5--7
(\cite{2023ApJ...956...52T,2026arXiv261131352S}) and in synergy with
the multi-epoch data from the synoptic {\it Rubin} facility
(\cite{2019ApJ...873..111I}) that would provide variability
information. However, the selection of the rare high $z$ quasars is
different from the maximization of bright quasars that is considered
here.

This study indicates that quasar searches with {\it Roman} are viable
at any redshift, although the sample will never be complete and without
spectroscopy it will suffer from significant stellar contamination.
Previous work has shown that variability information will help to
increase the selection efficiency.
The synergy with other facilities is critical, because the stellar
contamination decreases if some optical colors are included. They can
come from {\it Rubin} for the less crowded regions or from the
{\it Gaia} space telescope for the more crowded ones.

{\small
\bibliographystyle{abbrvnat}
\setlength{\bibsep}{-2pt}
\bibliography{biblio_roman_qsos.bib}
}

\end{document}